\documentclass[10pt]{wlscirep}
\usepackage[T1]{fontenc}
\usepackage{braket}
\usepackage{float}
\usepackage{bookmark}

\hypersetup{
  pdftitle={Experimental Demonstration of Quantum Optimization by Decoded Quantum Interferometry},
  pdfauthor={Wei-Ming Zhu, Jan Ljubas, Tian-Ci Tian, De-Tao Jiang, Tim Byrnes, He-Liang Huang}
}

\title{Experimental Demonstration of Quantum\\
  Optimization by Decoded Quantum Interferometry}
\author[1]{Wei-Ming~Zhu}
\author[2]{Jan~Ljubas}
\author[1]{Tian-Ci~Tian}
\author[1]{De-Tao~Jiang}
\author[3,4,$*$]{Tim~Byrnes}
\author[1,$\dagger$]{He-Liang~Huang}

\affil[1]{Henan Key Laboratory of Quantum Information and Cryptography, Zhengzhou, Henan 450000, China}
\affil[2]{Global College, Shanghai Jiao Tong University, Shanghai 200240, China}
\affil[3]{Department of Physics, New York University, New York, NY 10003, USA}
\affil[4]{Center for Quantum and Topological Systems (CQTS), NYUAD Research Institute, New York University Abu Dhabi, UAE}
\affil[$*$]{\href{mailto:tim.byrnes@nyu.edu}{tim.byrnes@nyu.edu}\qquad
  \textsuperscript{$\dagger$}\href{mailto:quanhhl@ustc.edu.cn}{quanhhl@ustc.edu.cn}}

\begin{abstract}
Optimization problems constitute one of the most important potential use cases of quantum computers, due
to their wide applicability in industry and science. Recently, a new approach to quantum optimization
called Decoded Quantum Interferometry (DQI) [Jordan \textit{et al.}, Nature 646, 831 (2025)] was
developed, showing a superpolynomial speedup over best known classical methods for the optimal
polynomial intersection problem. In this paper, we perform a proof-of-principle experimental
demonstration of the DQI algorithm for the two variable, three clause max-XORSAT problem. We show that
the DQI algorithm correctly identifies the optimal configuration for all problem instances, giving the
highest probability output for the solution state with high statistical~confidence.
\end{abstract}

\begin{document}
\raggedbottom
\maketitle
\thispagestyle{empty}

\section{Introduction}

Combinatorial optimization has long been regarded as one of the most promising applications of quantum
computing \cite{Abbas2024,Egger2025quantumoptimization,sanders2020compilation}.
Numerous approaches have been developed, including Grover-based approaches
\cite{grover1996fastquantummechanicalalgorithm,durr1996quantum}, quantum annealing and quantum adiabatic
computing \cite{finnila1994,kadowaki1998,farhi2001quantum,das2008colloquium,rajak2023quantum}, the
quantum approximate optimization algorithm (QAOA) \cite{farhi2014}, variational quantum eigensolvers
\cite{PeruzzoMcClean2014VQE}, quantum walks \cite{montanaro2015quantum}, Ising machines
\cite{mohseni2022ising}, and quantum semidefinite programming \cite{brandao2017quantum}. Despite nearly
three decades of extensive research, establishing a superpolynomial quantum speedup for combinatorial
optimization remains a major challenge. While existing approaches have demonstrated promising
performance on certain classes of problems, examples of superpolynomial quantum speedups with rigorous
guarantees on the quality of the solutions remain scarce \cite{pirnay2024principle}.

Recently, a fundamentally different approach to quantum optimization, known as Decoded Quantum
Interferometry (DQI), was introduced by Jordan and co-workers as a new framework for solving the
max-LINSAT family of optimization problems \cite{jordan2024}. Building upon earlier work demonstrating
quantum speedups for certain lattice and constraint satisfaction problems
\cite{chen2022quantum,yamakawa2024verifiable}, DQI combines quantum interference with (classical)
coding-theoretic decoding algorithms to construct quantum states with amplitudes that encode polynomial
transformations of the optimization objective function. In particular, for the Optimal Polynomial
Intersection (OPI) subclass of max-LINSAT, strong theoretical evidence suggests that DQI can achieve a
superpolynomial speedup over the best classical methods in obtaining an approximate solution. This
places DQI among the few quantum optimization algorithms for which rigorous evidence of a
superpolynomial quantum speedup exists for a practically relevant class of optimization problem.

\begin{figure}[!htbp]
    \centering
    \includegraphics[width=\textwidth]{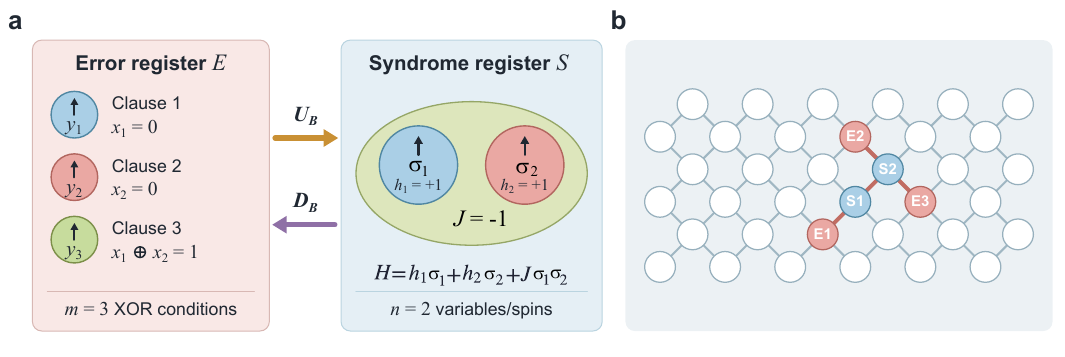}
    \caption{
        \textbf{Optimization by Decoded Quantum Interferometry (DQI).} \textbf{a.} Encoding of the
        max-XORSAT problem on the quantum registers. Each qubit in the ``error'' register $ E$ corresponds
        to each of the $ m $ clauses in the max-XORSAT problem, and the ``syndrome'' register contains the
        number of qubits associated with the max-XORSAT problem to be solved. We illustrate with the
        problem instance that we consider in this paper $ B = \left( \begin{smallmatrix}1 & 0 \\ 0 & 1 \\
        1 & 1\end{smallmatrix} \right) $, for the specific case of $ \vec{v}^T = (0,0,1) $.
        This is equivalent to the Ising Hamiltonian (\ref{isingham}) under the mapping $ \sigma_i =
        (-1)^{x_i} $. Arrows denote the encoding process $ U_B $ (Step 5 in Fig.~\ref{fig:dqi_circuit}a)
        and the decoding process $D_B$ (Step 6 in Fig.~\ref{fig:dqi_circuit}a). \textbf{b.} Partial view
        of the 36-qubit superconducting processor used in this experiment, showing the $E$ registers and
        the $ S $ registers. Lines connecting qubits (circles) correspond to the possible two-qubit
        couplings that are available.
    }
    \label{fig1}
\end{figure}

In this paper, we demonstrate a proof-of-principle implementation of DQI on a superconducting quantum
computer. We focus on the smallest nontrivial application of DQI, where we solve instances of the
max-XORSAT problem, consisting of three constraints and two binary variables (see Fig.~\ref{fig1}a).
Despite its small size, this example contains all the essential ingredients of the DQI algorithm,
including the preparation of a weighted Dicke-state superposition, the application of
constraint-dependent phases, syndrome computation, coherent decoding, and finally the Fourier transform
that produces amplitudes proportional to a polynomial in the objective function. To our knowledge, the
results presented here establish the first experimental realization of the essential components of the
DQI algorithm on a quantum computer. Although the optimization instance considered is intentionally
minimal, it demonstrates that the complete DQI workflow can be faithfully implemented using present-day
superconducting quantum technology.

\Needspace{12\baselineskip}
\section{Results}

\subsection{Optimization problem}

We first define the max-XORSAT optimization problem to be solved. Consider a vector of $ n $ binary
variables $ \vec{x}^T =(x_1, x_2, \dots , x_n ) \in \mathbb{F}_2^n $. The vector $ \vec{x} $ is then
subject to $ m $ linear constraints of the form
\begin{align}
    \label{maxxorsat}
    \vec{b}_i \cdot \vec{x} =\sum^n_{j=1} B_{ij}x_j = v_i ,
\end{align}
where $ i \in [1,m] $. The aim is to find the vector $ \vec{x} $ satisfying as many as possible of these
$m$ constraints. Here, $ B_{ij} \in \mathbb{F}_2$ are elements of an $ m \times n $ rectangular matrix $
B $.
The vector $ \vec{b}_i $ is the $i$th row of the $B $ matrix. The problem can also be formulated in
terms of an objective function to be maximized
\begin{align}
    \label{objfunc}
    f(\vec{x} ) = \sum_{i=1}^m (-1)^{\vec{b}_i \cdot \vec{x} + v_i} .
\end{align}
The max-XORSAT problem is a specific case of the more general max-LINSAT problem. The difference lies in
the use of field variables $\mathbb{F}_p $ instead of binary variables, and generalizing the equality in
(\ref{maxxorsat}) to being a member of a specified target set \cite{jordan2024,LjubasByrnes2026QDO}.

The specific problem that we will consider here is an $ n = 2 $ variable problem with $ m = 3 $
constraints with the matrix $ B = \left( \begin{smallmatrix}1 & 0 \\ 0 & 1 \\ 1 & 1\end{smallmatrix}
\right) $. The constraint parameters $ \vec{v}^T = (v_1, v_2, v_3 ) $ are kept general, with $ v_i \in
\{0, 1 \} $. The objective function to be maximized in this case is
\begin{align}
    f(\vec{x}) = (-1)^{x_1 + v_1} + (-1)^{x_2 + v_2} + (-1)^{x_1 + x_2 + v_3}.
    \label{ffunc}
\end{align}
This can be reformulated as an Ising model Hamiltonian to be minimized (see Fig.~\ref{fig1}a, using the
variables $ \sigma_j = (-1)^{x_j} $, with~Hamiltonian
\begin{align}
    \label{isingham}
    H = h_1 \sigma_1 + h_2 \sigma_2 +J \sigma_1 \sigma_2 ,
\end{align}
where $ h_1 = - (-1)^{v_1} $,  $ h_2 = - (-1)^{v_2} $, $ J = - (-1)^{v_3} $.

\Needspace{9\baselineskip}
\subsection{Decoded Quantum Interferometry}

The optimization problem presented in the previous section is solved using DQI by preparing the state
\begin{align}
    \label{dqistate}
    \ket{\text{DQI}} = \displaystyle \sum_{\vec{x} \in \mathbb{F}_p^n} P(f ( \vec{x}) )\ket{\vec{x}} ,
\end{align}
where $ P(z) $ is a retroaction polynomial of degree $ \ell $. The role of the retroaction polynomial is
to amplify the values of the largest values of the objective function $ f $, and diminish its smaller
values. Then by measuring (\ref{dqistate}) in the computational basis, states $ \ket{\vec{x}} $ with
high values of the objective function emerge with high probability. The amplifying factor can be
improved by choosing a high power $ \ell $, which comes as the expense of added circuit complexity.
In our demonstration, we use a first-order ($\ell=1$)~polynomial
\begin{align}
    \label{dqistateours}
    \ket{\text{DQI}} \propto \displaystyle \sum_{\vec{x} \in \mathbb{F}_p^n} ( f ( \vec{x}) +m
        )\ket{\vec{x}} ,
\end{align}
where we chose the added constant to ensure the amplitudes are non-negative since $ -m \le f(\vec{x}) $.

\begin{figure}[!htbp]
    \centering
    \includegraphics[width=.88\linewidth]{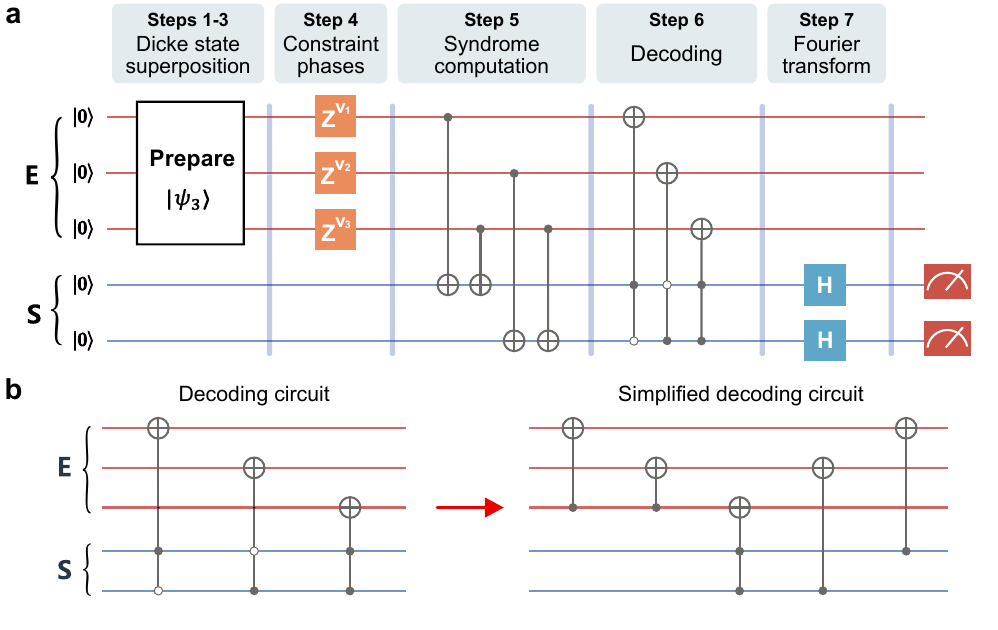}
    \caption{
        \textbf{Quantum circuit to implement Decoded Quantum Interferometry.}
        \textbf{a.} The DQI algorithm for the $m=3$, $n=2$ max-XORSAT instance with $ B = \left(
        \begin{smallmatrix}1 & 0 \\ 0 & 1 \\ 1 & 1\end{smallmatrix} \right) $ and $ \ell = 1 $. The $E$
        and $S$ correspond to the ``error'' and ``syndrome'' registers. The construction follows the 7
        step construction discussed in the Appendix, and consists of: Dicke-state superposition preparation
        (Steps~1--3), constraint phase addition (Step~4), syndrome computation $B^{T}\mathbf{y}$ (Step~5),
        disentangling by decoding (Step~6), and Fourier transform (Step~7).
        The state prepared in Steps 1--3 is $ \ket{\psi_3} = \frac{\sqrt{3}}{2}\ket{000} +
        \frac{1}{2\sqrt{3}}(\ket{100} + \ket{010} + \ket{001}) $. This state is prepared by an
        analytically designed quantum circuit (see Appendix~\ref{app:preparation}). \textbf{b.} Simplified
        circuit for Step 6 of the DQI algorithm, for the case $ \ell = 1 $. In the experimental
        implementation we use this replacement to reduce the number of non-native Toffoli gates while
        preserving the required action on the support of the prepared Dicke state.
    }
    \label{fig:dqi_circuit}
\end{figure}

The quantum circuit used to prepare (\ref{dqistateours}) is shown in Fig.~\ref{fig:dqi_circuit}a. The
circuit follows the 7-step construction of the DQI state (\ref{generaldqistate}) following Ref.
\cite{LjubasByrnes2026QDO} up to two changes (see Appendix). The first modification is that in
Steps~1--3, the Dicke state superposition is prepared directly using a parameterized circuit, instead of
using an additional ancilla register. This replacement is problem independent and only depends upon the
choice of $ \ell = 1 $ and the constant factor in (\ref{dqistateours}). The second modification is in
Step 6 of the algorithm, corresponding to the decoding step (Fig.~\ref{fig:dqi_circuit}b). Due to the
use of the $ \ell = 1 $ polynomial, it is possible to use a simplified decoding circuit to reduce the
number of Toffoli gates (see Appendix). This replacement is used as it does not affect the operation of
the circuit for the given inputs, but reduces the circuit depth considerably.

\Needspace{7\baselineskip}
\subsection{Experimental implementation}
All experiments were performed on a \(36\)-qubit programmable superconducting processor featuring a
two-dimensional cross-shaped architecture (Fig.~\ref{fig1}b). The processor comprises a $6 \times 6$
array of frequency-tunable transmon qubits, with nearest-neighbor coupling realized via dedicated
tunable couplers. The quantum processor is housed in a dilution refrigerator at a temperature of
approximately 17~mK. For the experiment, a T-shaped layout of five qubits was selected to give the best
experimental performance. See Appendix~\ref{app:device} for device details and
Appendix~\ref{app:layout} for the qubit layout.

\subsection{Circuit verification}

To verify the correctness of the quantum circuit implementation, we track the evolution of the quantum
state during the DQI algorithm, by tomographically reconstructing the density matrices of the
intermediate states on the $ E$ register during the DQI circuit in Fig.~\ref{fig:dqi_circuit}a. We
examine the state after Step 3 (Dicke state superposition) and Step 6 (decoding), at which points the
$E$ and $ S$ registers should be disentangled. We observe good consistency between the experimentally
obtained results and the ideal states, showing a similar pattern of density matrix elements. In
particular, the reconstructed density matrix after Step 3 reproduces the characteristic diagonal and
off-diagonal features of the ideal Dicke state superposition. After Step 6, the dominant population in
the \(\vert 000\rangle\) state is consistent with the expected action of the decoding operation
(see also Appendix~\ref{app:tomography}). The remaining discrepancies are consistent with the effects
of decoherence and technical noise.

\begin{figure}[!htbp]
    \centering
    \includegraphics[width=\linewidth,trim=3bp 5bp 5bp 11bp,clip]{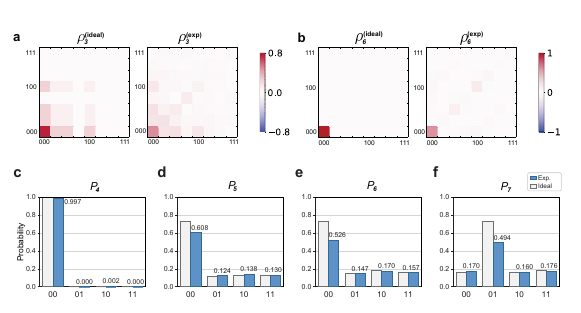}
    \caption{
        \textbf{Intermediate states during the DQI algorithm.} Ideal values and tomographic
        reconstructions of the real component of the density matrix for the quantum state in the \(E\)
        register after \textbf{a.} Step 3, \textbf{b.} Step 6 of the DQI circuit shown in
        Fig.~\ref{fig:dqi_circuit}a. The ideal state after Step 3 is $ | \psi_3 \rangle $ and after Step 6
        is $ |000 \rangle$.
        Computational basis probabilities for the ideal and experimental states in the $ S$ register after
        \textbf{c.} Step 4, \textbf{d.} Step 5, \textbf{e.} Step 6, \textbf{f.} Step 7 of the DQI circuit
        shown in Fig.~\ref{fig:dqi_circuit}a. We use the problem instance $ \vec{v}^T = (0,1,1) $ for all
        cases.
    }
    \label{fig4}
\end{figure}

Furthermore, to observe the changes in the $S$ register, we also tracked the corresponding probability
distributions of the quantum states in the computational basis after Steps~4--7 of the DQI algorithm.
The ideal and experimental probabilities are shown in Fig.~\ref{fig4}c--f. At all points in the circuit,
consistency is seen between the theoretical probabilities and experimentally observed outcomes. In
particular, after Step 7, the results show that the probabilities of the bit strings corresponding to
the optimal solutions are correspondingly amplified and can be clearly distinguished from other
solutions.

\subsection{Constraint variation}

We now turn to examining different instances of the max-XORSAT problem. By modifying the input
parameters $ \vec{v} $ of the algorithm,
we may impose different constraints and change the problem instance to be solved. For our chosen $ B $
matrix, the probability distributions for the four cases $ \vec{v}^T = \{(0,1,1), (0,0,0), (1,1,0),
(1,0,1)\} $ give a non-degenerate maximal solution for (\ref{ffunc}). We focus on these cases for
clarity as other choices of $ \vec{v} $ have degenerate solutions.

\begin{figure}[!htbp]
    \centering
    \includegraphics[width=.765\linewidth,trim=7bp 3bp 14bp 0bp,clip]{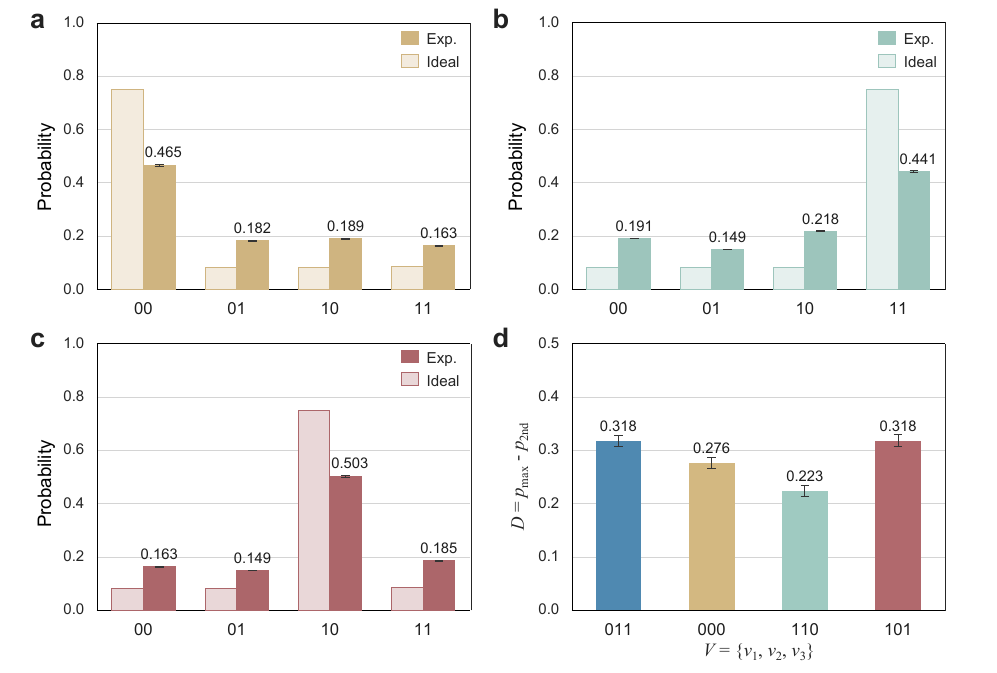}
    \caption{
        \textbf{Output of the DQI algorithm for different problem instances.}
        \textbf{a--c.} Experimental and ideal measurement probabilities of the $ S$ register for different
        constraints $ \vec{v}^T = \{(0,0,0), (1,1,0), (1,0,1)\} $, respectively.
        \textbf{d.} Statistics of the highest probability solutions for different constraints $ \vec{v}$.
        Error bars indicate 95\% confidence intervals from multinomial bootstrapping (20,000 shots, 50,000
        resamples).
    }
    \label{fig5}
\end{figure}

\Needspace{9\baselineskip}
In Fig.~\ref{fig5}a--c, we show the output measurement probabilities of the DQI algorithm for various
problem instances. We see that for all problem instances, the highest probability state for the ideal
and experimental values are in agreement. Together with Fig.~\ref{fig4}f, this confirms that the DQI
algorithm identifies the optimal solution of the max-XORSAT problem. To observe the statistical
confidence of identifying the correct solution, we calculate the difference between the largest and
second largest~probabilities
\begin{equation}
    D = p_{\text{sol}} - \max_{i\ne \text{sol}} p_i ,
\end{equation}
together with its error estimate. Our results are shown in Fig.~\ref{fig5}d. Based on the statistics of
20,000 measurement shots per problem instance, the 95\% confidence intervals for $D$ remain well above
zero for all instances, demonstrating the robustness of solution identification against finite-shot
statistical fluctuations.

\section{Discussion}
\label{Discussion_future_work}

In this paper, we experimentally demonstrated a minimal example of the DQI algorithm on a
superconducting qubit processor. We focused on an $n =2 $ variable and $ m = 3 $ constraint max-XORSAT
problem with various constraint choices. It was shown that the DQI algorithm can be effectively used to
solve the max-XORSAT problem, by identifying the most optimal configuration.
While our problem instance only has a small number of variables, the executed algorithm shows all the
main components of the DQI algorithm, including the preparation of weighted Dicke-state superpositions,
implementation of constraint-dependent phases, construction of syndrome states through multiplication by
the transpose of the constraint matrix, reversible decoding, coherent uncomputation of the auxiliary
error register, and the final interference step that generates the desired optimization state.
Consequently, the experiment constitutes a complete proof-of-principle realization of the DQI protocol.

Our work represents only the first step towards the larger aim of demonstrating a quantum advantage in
optimization problems with quantum mechanical approaches. In addition to scaling up the problem size,
DQI may need to be applied to a different problem class other than max-XORSAT, since no quantum
advantage over the best specialized classical algorithms has been established for this problem
\cite{jordan2024,parekh2026limitations}. Potential targets for future experimental implementations of
DQI include OPI and its generalizations, which involve more sophisticated decoding procedures for
algebraic codes such as Reed–Solomon and Reed–Muller codes. We anticipate that these developments will
constitute an important step toward demonstrating that quantum computers can be applicable for practical
optimization problems.

\Needspace{9\baselineskip}

\section{Acknowledgements}
This work is supported by the National Natural Science Foundation of China (Grant No. 12674610);
the Natural Science Foundation of Henan (Grant No. 242300421049); the National Natural Science
Foundation of China (Grant No. 12274464). T.~B. is supported by Tamkeen under the NYU Abu Dhabi Research
Institute grant CG008.

\section{Author contributions}
J.L. and T.B. designed the theoretical scheme and performed the theoretical analysis. W.~Z., T.~T.,
D.~J., and H.~H. performed the experiments. W.~Z., J.~L., T.~B., and H.~H. wrote the paper.



\bibliography{references}

\clearpage
\appendix
\setcounter{secnumdepth}{2}
\titleformat{\section}
  {\Large\sffamily\bfseries}{Appendix~\thesection.}{.4em}{#1}
\titleformat{\subsection}
  {\large\sffamily\bfseries}{\thesubsection}{.5em}{#1}
\titlespacing*{\subsection}{0pt}{2.5ex plus 3pt minus 2pt}{5pt}
\setlength{\intextsep}{8pt plus 2pt minus 2pt}

\counterwithin*{figure}{section}
\counterwithin*{table}{section}
\counterwithin*{equation}{section}
\renewcommand{\thefigure}{\thesection\arabic{figure}}
\renewcommand{\thetable}{\thesection\arabic{table}}
\renewcommand{\theequation}{\thesection\arabic{equation}}
\renewcommand{\theHfigure}{app.\thesection.\arabic{figure}}
\renewcommand{\theHtable}{app.\thesection.\arabic{table}}
\renewcommand{\theHequation}{app.\thesection.\arabic{equation}}

\section{DQI algorithm}

For the max-XORSAT problem, the DQI state to be prepared is \cite{jordan2024,LjubasByrnes2026QDO}
\begin{align}
    \ket{\text{DQI}} = \frac{1}{\sqrt{2^n}}\sum_{k=0}^\ell \frac{w_k}{\sqrt{\binom{m}{k}} }
        \sum_{|\vec{y}|=k} \sum_{\vec{x}}(-1)^{\vec{v} \cdot \vec{y} + (B^T
        \vec{y})\cdot\vec{x}}\ket{\vec{x}} ,
    \label{generaldqistate}
\end{align}
where $ w_k $ are weight factors chosen according to the polynomial $ P(z) $.
The steps to construct the state (\ref{generaldqistate}) follow the seven-step construction of Ref.
\cite{LjubasByrnes2026QDO}. We start by writing the normalized version of the DQI state
(\ref{dqistateours}), which is
\begin{align}
    \label{dqistateourtarget}
    \ket{\text{DQI}} = \frac{1}{4 \sqrt{3}} \sum_{\vec{x} \in \mathbb{F}_p^n} ((-1)^{x_1 + v_1} + (-1)^{x_2
        + v_2} + (-1)^{x_1 + x_2 + v_3} + 3 )\ket{\vec{x}} .
\end{align}
From Eq. (40) in Ref. \cite{LjubasByrnes2026QDO}, $ u_0 = \sqrt{3}/4 $ and $ u_1 = 1/(4 \sqrt{3}) $.
Then from $ w_k = u_k \sqrt{2^n \binom{m}{k}} $, we have $ w_0 = \sqrt{3}/2$ and $ w_1 = 1/2 $ as the
weight factors of the Dicke states.

\paragraph{Steps~1--3: Dicke state superposition preparation}

The first step is to prepare Dicke states in a superposition with appropriate weights. This corresponds
to the Steps~1--3 in Ref. \cite{LjubasByrnes2026QDO}. Equation (56) in Ref. \cite{LjubasByrnes2026QDO}
in our case is
\begin{align}
    \ket{\psi_3} = \frac{\sqrt{3}}{2}\ket{000} + \frac{1}{2\sqrt{3}}(\ket{100} + \ket{010} + \ket{001}) .
    \label{psi3state}
\end{align}

In the original DQI algorithm of Ref. \cite{jordan2024}, this state is prepared with an additional
ancilla register (the $W$ register). Since (\ref{psi3state}) is problem independent, we instead opt to
prepare it by a parameterized quantum circuit with optimized parameters. Specific details of the
parameters and the circuit used are given in Appendix~\ref{app:preparation}.

\paragraph{Step 4: Add constraint phases}
Following Eq. (57) in Ref. \cite{LjubasByrnes2026QDO}, the constraint phases are added by applying $U_4
= Z^{v_1} \otimes Z^{v_2} \otimes Z^{v_3}$. The resultant state is
\begin{align}
    \ket{\psi_4} = \frac{\sqrt{3}}{2}\ket{000} + \frac{1}{2\sqrt{3}}((-1)^{v_1}\ket{100} +
        (-1)^{v_2}\ket{010} + (-1)^{v_3}\ket{001}) .
\end{align}

\paragraph{Step 5: Syndrome computation}
The next step produces the state $ U_B |\vec{y} \rangle |0 \rangle^{\otimes 2 } = |\vec{y} \rangle | B^T
\vec{y} \rangle $. Since for our chosen problem
\begin{align}
    B^T \vec{y} = \begin{pmatrix}
    y_1 \oplus y_3 \\
    y_2 \oplus y_3
    \end{pmatrix}
\end{align}
this can be implemented using the circuit shown in Fig.~\ref{fig:dqi_circuit}.  The resultant state is
\begin{align}
    \ket{\psi_5} = \frac{\sqrt{3}}{2}\ket{000}_E\ket{00}_S +
        \frac{1}{2\sqrt{3}}((-1)^{v_1}\ket{100}_E\ket{10}_S + (-1)^{v_2}\ket{010}_E\ket{01}_S +
        (-1)^{v_3}\ket{001}_E\ket{11}_S) .
    \label{psi5}
\end{align}

\paragraph{Step 6: Disentangling by decoding}

In the DQI algorithm, the decoding operation is formulated abstractly as a reversible implementation of
a classical decoding algorithm acting on syndrome states. In practice, however, constructing such a
unitary requires careful consideration of both correctness and hardware efficiency. We therefore develop
an explicit reversible decoder based on the majority-vote decoder of the three-bit repetition code and
show how it can be implemented using elementary quantum gates.

\Needspace{10\baselineskip}

Specifically, using classical coding theory, we need a reversible (bijective) decoding function $D_B$
defined on the relevant syndrome set, which performs $ D_B(B^T \vec{y} ) = \vec{y} $.
In terms of the quantum state, the aim is to disentangle the $E$ register from the $S$ register in
(\ref{psi5}).
This can be implemented by the majority vote syndrome decoder for the [3,1,3] repetition code,
restricted to the weight-1 errors. The circuit for this consists of three Toffoli gates, as shown in
Fig.~\ref{fig:dqi_circuit}b. This has the action in the computational~basis:
\begin{align}
    D_B |000 \rangle_E |00 \rangle_S & = |000 \rangle_E |00 \rangle_S \\
    D_B |010 \rangle_E |01 \rangle_S & = |000 \rangle_E |01 \rangle_S \\
    D_B |100 \rangle_E |10 \rangle_S & = |000 \rangle_E |10 \rangle_S \\
    D_B |001 \rangle_E |11 \rangle_S & = |000 \rangle_E |11 \rangle_S .
\end{align}
The resultant state at the end of this is
\begin{align}
    \ket{\psi_6} = \frac{\sqrt{3}}{2} \ket{00} + \frac{1}{2\sqrt{3}}((-1)^{v_1}\ket{10} + (-1)^{v_2}\ket{01}
        + (-1)^{v_3}\ket{11}) .
\end{align}

Here we note that since the $\ell=1$ implementation populates only the weight-zero and weight-one Dicke
states, the syndrome map induced by the constraint matrix is injective on the relevant subspace.
Consequently, the majority-vote decoder acts as an exact inverse of the syndrome mapping, coherently
returning every populated basis state of the auxiliary error register to the all-zero state. By
linearity, this establishes that the entire Dicke-state superposition is correctly uncomputed without
disturbing the encoded amplitudes or phases.

\paragraph{Step 7: Fourier transform}

The final step is to perform a Fourier transform (Hadamard transform for the max-XORSAT case) which
creates the phase factors $ (-1)^{(B^T \vec{y}) \cdot \vec{x}} $. In our case we have
\begin{align}
    \ket{\psi_7} = \frac{\sqrt{3}}{4}\sum_{\vec{x}}\ket{\vec{x}} +
    \frac{1}{4\sqrt{3}}
    \sum_{\vec{x}}
    \left( (-1)^{v_1+x_1} + (-1)^{v_2+x_2} + (-1)^{v_3+x_1+x_2} \right)
    \ket{\vec{x}} ,
\end{align}
which coincides with the DQI state (\ref{dqistateourtarget}).

\Needspace{20\baselineskip}

\section{Circuit simplification}

In Step 6 of the DQI circuit, the decoder is implemented by three Toffoli gates (see
Fig.~\ref{fig:dqi_circuit}a). In our superconducting quantum processor, all gates must be decomposed to
one and two-qubit gates. Since each Toffoli gate requires decomposition to at least six CNOT gates
\cite{shende2008cnot}, this step adds considerable circuit complexity. We may further simplify the
circuit, since the decoder is only required to invert $B^T$ on the support of the prepared Dicke state
($|y| \leq \ell$). For $\ell=1$, the map $B^T$ is injective on $\{000,100,010,001\}$, so the
majority-vote decoder acts as an exact inverse on all populated basis states. Consequently, the error
register is coherently uncomputed to $\ket{000}$, reproducing the required $\ket{y}_E\ket{B^T\vec{y}}_S
\mapsto \ket{0}_E\ket{B^T\vec{y}}_S$ action. Assuming the weight-1 Dicke state input, the subcircuit in
Fig.~\ref{fig:dqi_circuit}b produces the same output as the original three Toffoli circuit.

\Needspace{50\baselineskip}

\section{Experimental details and additional results}
\label{app:experiments}

\subsection{Experimental device}
\label{app:device}

\begin{figure}[H]
    \centering
    \begin{minipage}{.62\linewidth}
        \includegraphics[width=\linewidth]{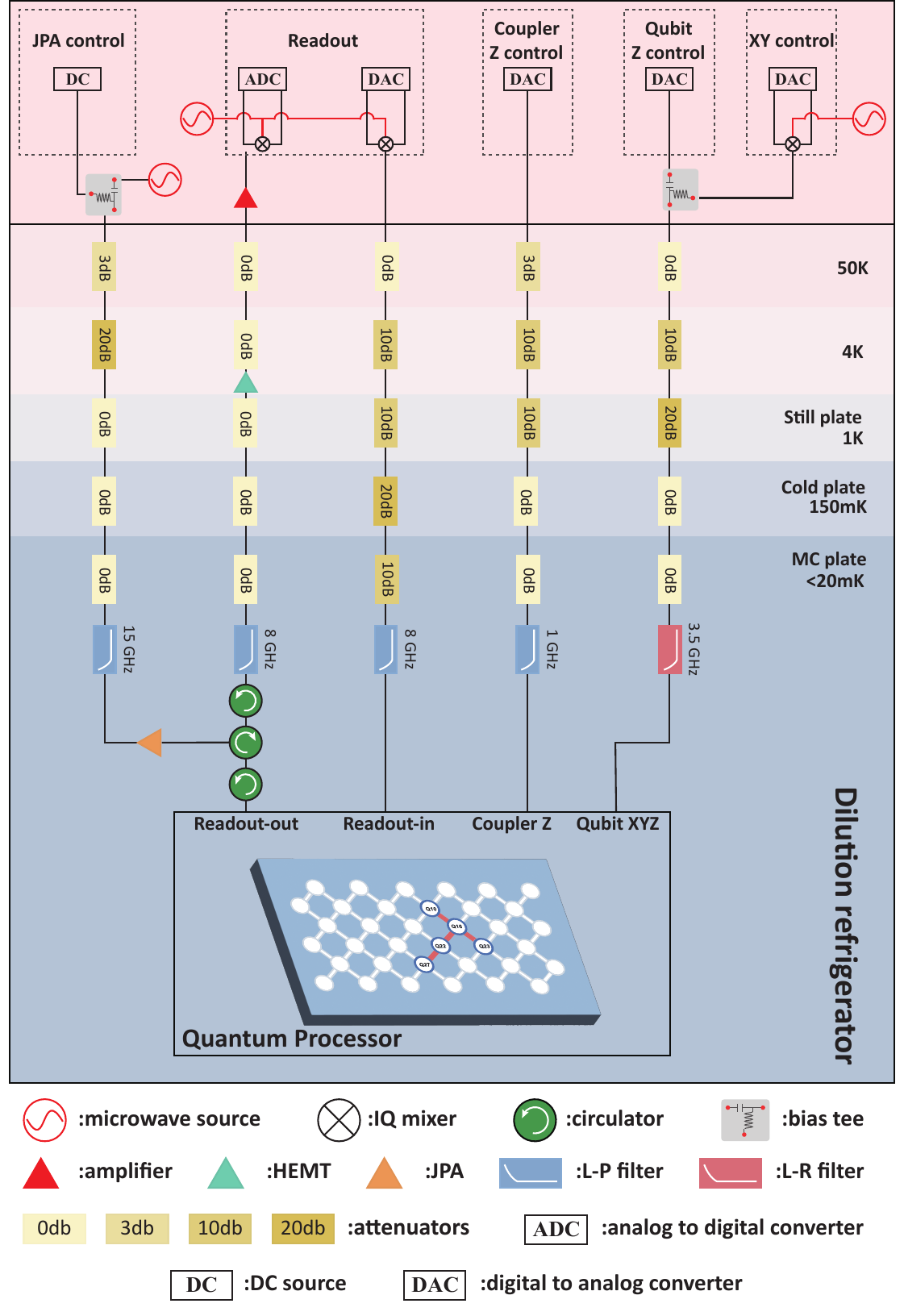}
    \end{minipage}\hfill
    \begin{minipage}{.34\linewidth}
        \captionsetup{skip=0pt}
        \caption{
            \textbf{Schematic illustration of the superconducting quantum processor.}
            Each qubit is equipped with independent XY and Z control lines. Room-temperature
            digital-to-analog converters (DACs) generate the XY and Z control pulses, which are combined
            via bias tees before being delivered to the quantum processor. Readout probe pulses and the
            JPA pump signal are produced by microwave sources and mixers. To suppress noise, attenuators
            and filters are installed at multiple temperature stages. The readout signals undergo
            three-stage amplification: first by a Josephson parametric amplifier (JPA) operating at 20~mK,
            then by a high-electron-mobility transistor (HEMT) at 4~K, and finally by room-temperature
            amplifiers. Analog-to-digital converter (ADC) modules handle digitization and demodulation. A
            DC source supplies the static flux bias for the JPA, and frequency tuning is achieved through
            flux bias lines that combine Z-control pulses with microwave signals.
        }
        \label{fig:device}
    \end{minipage}
\end{figure}

A schematic of the experimental setup is shown in Fig.~\ref{fig:device}. Each qubit is equipped with
independent XY and Z control lines. Room-temperature digital-to-analog converters (DACs) generate the XY
and Z control pulses; these pulses are combined via bias tees before entering the quantum processor.
Microwave sources and mixers are used to generate the readout probe pulses and the JPA pump signal. To
ensure optimal performance and minimize noise, attenuators and filters are strategically placed at
multiple temperature stages of the system.

The readout signals go through a three-stage amplification chain: a Josephson parametric amplifier (JPA)
operating at the base temperature of 20~mK provides the first stage, followed by a
high-electron-mobility transistor (HEMT) at the 4~K stage, and finally room-temperature amplifiers.

The signals are then digitized and demodulated by analog-to-digital converter (ADC) modules. The DC
source supplies the static flux bias required for the JPA operation, and the flux bias lines enable
precise frequency tuning by combining Z-control pulses with microwave signals.

\begin{figure}[H]
    \centering
    \includegraphics[width=\linewidth,trim=15bp 10bp 15bp 17bp,clip]{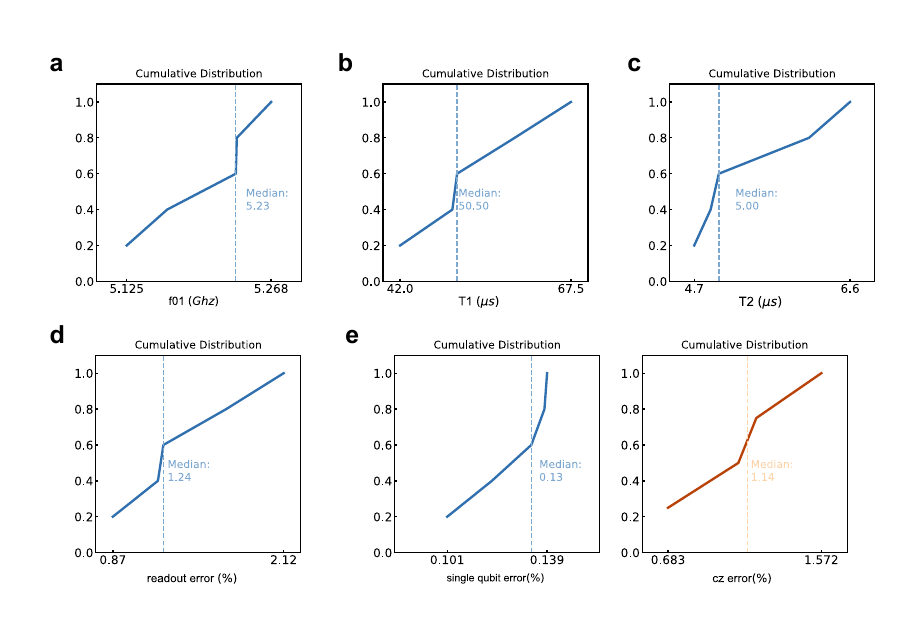}
    \caption{
        \textbf{Device parameters of the superconducting quantum processor.}
        \textbf{a.} Distribution of idle frequencies for the qubits, with a median value of 5.23~GHz.
        \textbf{b.} Distribution of $T_1$ relaxation times, with a median of 50.50~$\mu$s.
        \textbf{c.} Distribution of $T_2$ coherence times, with a median of 5.00~$\mu$s.
        \textbf{d.} Distribution of readout errors, with a median of 1.24\%.
        \textbf{e.} Distribution of gate error rates for single-qubit gates, with a median of 0.13\%, and
        for CZ gates, with a median of 1.14\%.
    }
    \label{fig:error}
\end{figure}

After calibration and optimization, the performance metrics of the quantum processor are summarized in
Fig.~\ref{fig:error}. The median qubit idle frequency is 5.23~GHz. The median $T_1$ relaxation time is
50.50~$\mu$s, and the median $T_2$ coherence time is 5.00~$\mu$s. The median readout error across the
qubits is 1.24\%. For gate operations, the median single-qubit gate error is 0.13\%, and the median CZ
gate error is 1.14\%. These parameters were extracted through rigorous characterization to ensure the
reliability and accuracy of the experimental results.

\subsection{Preparing the Dicke-state superposition}
\label{app:preparation}

\begin{figure}[H]
    \centering
    \includegraphics[width=\linewidth,trim=8bp 10bp 10bp 10bp,clip]{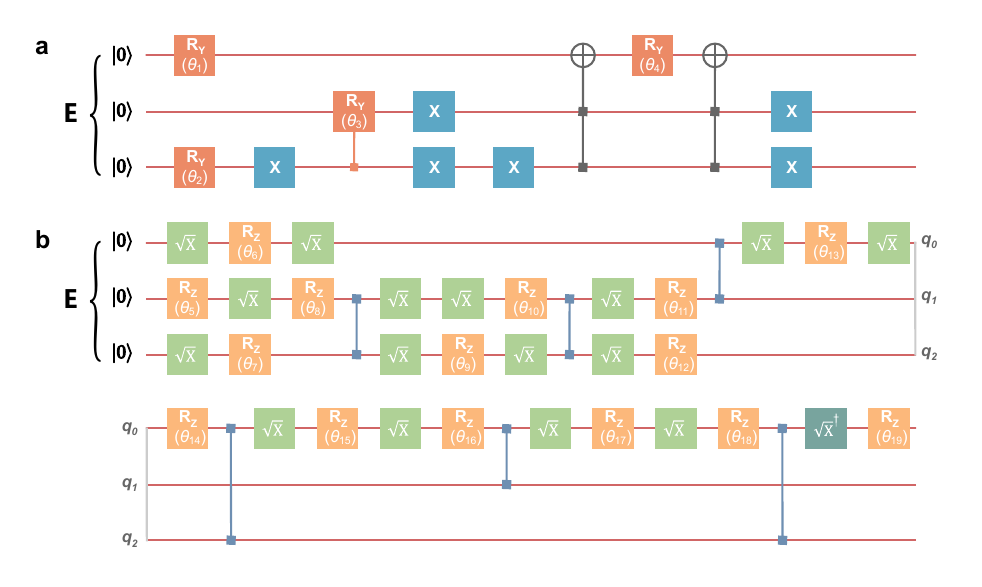}
    \caption{
        \textbf{Quantum circuit for preparing the target state (\ref{eq:app-psi3state}).}
        \textbf{a.} High-level circuit for preparing the target state. Here, $R_y (\theta) $ denotes a
        Pauli $ Y $-rotation with angle $ \theta $.
        \textbf{b.} Circuit for preparing the target state using the gate set $\{\sqrt{X},
        \sqrt{X}^{\dagger}, R_z(\theta), CZ\}$ available on the quantum processor. Circuit diagram shows
        only the Error register qubits.
        All parameters used in the circuit are listed in Table~\ref{tab1}.
    }
    \label{fig:circuit}
\end{figure}

In this section we show the circuit implementation details of preparing the Dicke state superposition in
Steps~1--3 of the DQI circuit as described in the Methods. The ideal state is given by
\begin{equation}
    |\psi_3\rangle = \frac{\sqrt{3}}{2}|000\rangle +
        \frac{1}{2\sqrt{3}}(|100\rangle+|010\rangle+|001\rangle).
    \label{eq:app-psi3state}
\end{equation}
While it is possible to produce this state using the two-register approach (the $W$ and $E$ registers)
of Ref. \cite{jordan2024,LjubasByrnes2026QDO}, we opt for a more direct approach for simplicity. Since
the state $ |\psi_3\rangle $ does not involve any problem parameters, it can be produced ``offline''
independently of the problem instance. An ancilla-free method of preparing this state is given by the
quantum circuit shown in Fig.~\ref{fig:circuit}a, starting from the initial state $|000\rangle$.

In our superconducting qubit processor, the native gate set consists of $\{\sqrt{X}, \sqrt{X}^{\dagger},
R_z(\theta), CZ\}$. We therefore need to decompose the circuit of Fig.~\ref{fig:circuit}a into these
lower-level gates. The resulting gate implementation is shown in Fig.~\ref{fig:circuit}b. The required
angular parameters are shown in Table~\ref{tab1}.

\begin{table}[H]
    \captionsetup{position=top}
    \centering
    \caption{
        \textbf{Circuit parameter values used in Fig.~\ref{fig:circuit}.}
        The parameters are analytically determined to ideally prepare state (\ref{eq:app-psi3state}) with the two
        circuits in Fig.~\ref{fig:circuit}. Angles are in radians.
    }
    \label{tab1}
    \small
    \renewcommand{\arraystretch}{1.32}
    \setlength{\tabcolsep}{13pt}
    \begin{tabular}{@{}c r c r c r c r@{}}
        \toprule
        \textbf{Param.} & \textbf{Value} & \textbf{Param.} & \textbf{Value} &
        \textbf{Param.} & \textbf{Value} & \textbf{Param.} & \textbf{Value} \\
        \cmidrule(lr){1-2} \cmidrule(lr){3-4} \cmidrule(lr){5-6} \cmidrule(lr){7-8}
        $\theta_1$  & 0.322   & $\theta_6$  & $-3.142$ & $\theta_{11}$ & $-3.142$ & $\theta_{16}$ & $-3.142$ \\
        $\theta_2$  & 0.586   & $\theta_7$  & $-1.571$ & $\theta_{12}$ & 2.981    & $\theta_{17}$ & 2.981    \\
        $\theta_3$  & 0.613   & $\theta_8$  & $-2.556$ & $\theta_{13}$ & $-3.142$ & $\theta_{18}$ & $-4.712$ \\
        $\theta_4$  & $-0.322$& $\theta_9$  & $-1.265$ & $\theta_{14}$ & $-3.142$ & $\theta_{19}$ & $-1.571$ \\
        $\theta_5$  & 1.732   & $\theta_{10}$ & 2.835   & $\theta_{15}$ & 2.981    &             &          \\
        \bottomrule
    \end{tabular}
\end{table}

The circuit in Fig.~\ref{fig:circuit}b has a circuit depth that is considerably greater than that of the
original circuit in Fig.~\ref{fig:circuit}a. To avoid excessively deep quantum circuits which are more
susceptible to decoherence, the decomposed circuit is further optimized by merging single-qubit gates,
eliminating redundant gates, and applying similar strategies, with the aim of making the circuit as
concise and clear as possible while minimizing the circuit depth to ensure accuracy. The quality of the
prepared quantum states is discussed further in Appendix~\ref{app:tomography}.

\subsection{Qubit layout}
\label{app:layout}

\begin{figure}[H]
    \centering
    \begin{minipage}{.68\linewidth}
        \includegraphics[width=\linewidth,trim=10bp 12bp 10bp 10bp,clip]{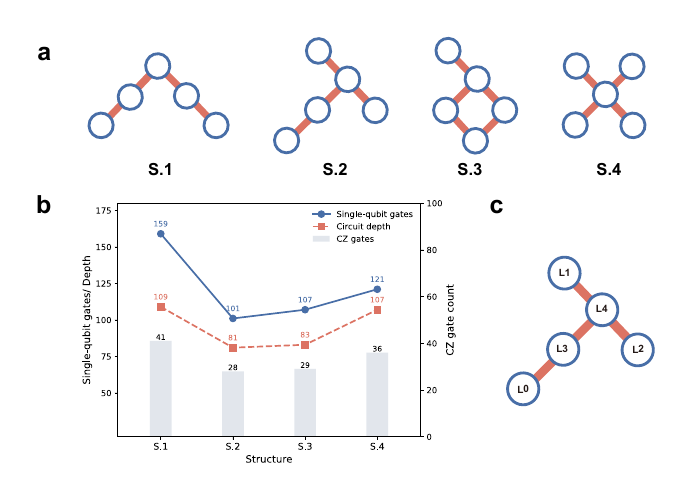}
    \end{minipage}\hfill
    \begin{minipage}{.28\linewidth}
        \captionsetup{skip=0pt}
        \caption{
            \textbf{Candidate qubit layouts and their resource cost.}
            \textbf{a.} Four trial topologies for 5 qubits.
            \textbf{b.} Minimum resource cost for each topology, obtained by exhaustively searching over
            all qubit permutations. The T-shaped topology achieves the best performance (multiple equally
            good configurations may exist).
            \textbf{c.} The best-performing T-shaped topology and one of its optimal qubit permutations
            selected for circuit mapping.
        }
        \label{fig:T}
    \end{minipage}
\end{figure}

The T-shaped layout of qubits used on the quantum processor was determined by an exhaustive search over
common topologies and all permutations of physical qubit positions. Among the configurations that
met the requirements of shallow circuit depth and a small number of gate operations, we selected a
configuration with the shallowest circuit depth. Multiple arrangements offered equally favorable
results; the arrangement adopted here is one of them. This process and the selected result are
illustrated in Fig.~\ref{fig:T}.

\subsection{Tomography of the error register after Step 6 of the DQI algorithm}
\label{app:tomography}

In this section, we show additional tomography results for the state after Step 6 of the DQI circuit in
Fig.~\ref{fig:dqi_circuit}a of the main text. We perform this for the four problem instances $ \vec{v}^T = \{(0,1,1),
(0,0,0), (1,1,0), (1,0,1)\} $. At this point in the circuit, ideally, the $ E $ register should return
to the $|000\rangle$ state.

\begin{figure}[H]
    \centering
    \includegraphics[width=\linewidth,trim=5bp 1bp 2bp 6bp,clip]{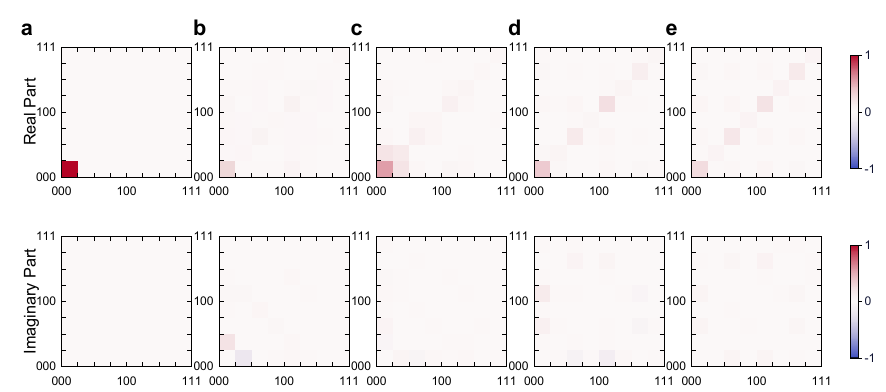}
    \caption{
        \textbf{Density matrices of the $ E $ register after Step 6 of the DQI algorithm.}
        Upper row shows the real part while the lower row shows the imaginary part. Density matrices
        correspond to \textbf{a.} ideal theoretical results, \textbf{b--e.} tomographically reconstructed
        density matrices from the experiment. Problem instances correspond to \textbf{b.} $\vec{v}^T
        =(0,1,1) $, \textbf{c.} $\vec{v}^T =(0,0,0) $, \textbf{d.} $\vec{v}^T =(1,1,0) $, \textbf{e.}
        $\vec{v}^T =(1,0,1) $.
    }
    \label{fig:final}
\end{figure}

Figure~\ref{fig:final} shows our results, showing the real and imaginary parts of density matrix
separately. The results show that the tomographically reconstructed matrices are largely consistent with
the ideal ones: despite the presence of noise, the register is found in $|000\rangle$ with high
probability, and the imaginary parts of its entries are negligible. This is consistent across various
problem instances $\vec{v}$, showing that the experimental results are in good agreement with the
theoretical predictions.

\end{document}